\documentclass[a4paper,11pt]{article}
\usepackage[utf8]{inputenc}
\usepackage[margin=1.25in]{geometry}
\usepackage[english]{babel}
\usepackage{amsmath,amssymb,amsthm,enumitem,setspace,xcolor}
\usepackage{csquotes}
\usepackage{authblk} % Provides \affil and author affiliation formatting
\usepackage[small,bf]{titlesec}
\titlelabel{\thetitle.\hspace{0.5em}}
\usepackage[colorlinks,allcolors=black]{hyperref}

\usepackage[style=numeric-comp,giveninits=true,language=auto,autolang=other,maxbibnames=100,mincrossrefs=100,sorting=nyt]{biblatex}
\renewrobustcmd*{\bibinitdelim}{\,}
\renewbibmacro*{in:}{}

\newcommand{\as}{\text{a.s.}}
\renewcommand{\P}{\mathrm{P}}
\newcommand{\E}{\mathrm{E}}
\newcommand{\I}{\mathrm{I}}

\newcommand{\F}{\mathcal{F}}

\newcommand{\R}{\mathbb{R}}
\renewcommand{\hat}{\widehat}
\renewcommand{\epsilon}{\varepsilon}

\newcommand{\bW}{\bar W}

\newtheorem{theorem}{Theorem}[section]

\newtheorem{proposition}{Proposition}[section]
\newtheorem{lemma}{Lemma}
\newtheorem{definition}{Definition}
\newtheorem{remark}{Remark}

\begin{document}
	
\title{ \Large A Prediction Market Model with Continuous-Time Forecasts}
\author[1,3]{Dmitry Shatilovich}
\author[2,3]{Aleksandra Tokaeva}
\affil[1]{Lomonosov Moscow State University, Moscow. E-mail: shatiltop@mail.ru}
\affil[2]{Steklov Mathematical Institute of the Russian Academy of Sciences, Moscow. \ E-mail: aaltokaeva@gmail.com}
\affil[3]{Vega Institute Foundation, Moscow.}
	\date{}
	\onehalfspacing
	\maketitle

	\begin{abstract}
This paper considers a probabilistic model of a prediction market in continuous time, extending the existing discrete-time model: agents trade contracts whose payoffs are determined by the values of a sequence of random vectors, and may adjust their bets within each trading period as new information becomes available. We obtain a necessary and sufficient condition for the survival of an agent's strategy and show that, if the market contains an agent following a survival strategy, then contract prices converge (in an integral sense) to the conditional expectations of the payoffs, i.e., they are asymptotically accurate forecasts.
		
	\end{abstract}
	
\section{Introduction}
Prediction markets are special platforms designed to elicit information dispersed among agents. In these markets, agents buy and sell contracts linked to the outcomes of future events. The market price of a contract can be used as a forecast of the probability of an event.
	
Examples of currently existing prediction markets include the Iowa Electronic Market (since 1988), PredictIt (since 2014), and Polymarket (since 2020).
In the past, before the development of public-opinion polling methods, prediction markets were used to forecast the outcomes of US presidential elections (see \cite{RhodeStrumpf04}).
It has been observed that prediction markets can provide accurate forecasts and outperform traditional statistical methods \cite{BergRietz03}.
Surveys of the literature on prediction markets can be found in \cite{TatsiopoulosTziralis07,HornIvens14}.
	
One of the important questions in the theory of prediction markets concerns
the accuracy of the forecasts they produce. In \cite{Zhitlukhin2026}, a discrete-time prediction market model was constructed, and it was proved that if the market contains agents who make correct (or asymptotically correct) forecasts for the next period, then the prices of contracts converge to the conditional expectations of the random variables for the next period.
	
The model is organized as follows: time is divided into trading periods; at the beginning of each period, agents allocate their capital among contracts whose payoffs are made at the end of the period, and prices are determined by the conditions of self-financing and absence of arbitrage. Thus, the model yields only a single-time market forecast based on the information available at the beginning of the period, and does not take into account additional information that may arrive during the period.
	
The aim of this paper is to propose a model that removes this limitation. To this end, we move to continuous time: agents can dynamically adjust their bets within each trading period as new information becomes available. We call a strategy \emph{survival} if the capital of the agent using it does not tend to zero, regardless of the strategies of the other agents. We derive a necessary and sufficient condition for a strategy to survive and show that the presence of agents using survival strategies implies that the contract prices converge to the true conditional expectations of the corresponding random variables.
	
The novelty of the proposed model is as follows. Bets are placed gradually: their allocation $\lambda_t^m$ among contracts may depend on the information $\mathcal F_t$ becoming available during the period, while the rate at which reserved funds are spent is specified by a function $G$ chosen by the market organizer. By choosing $G$, one can obtain, for example, a model with $k$ bets per period (for $k=1$, we recover the model of \cite{Zhitlukhin2026}) or a model with continuous betting.
	
The main result of the present paper is Theorem~\ref{th1}, which states that a strategy $\lambda_t$, whose components are bounded away from zero, survives if and only if it is asymptotically accurate in the following sense
	\[
	\int_{[0,\infty)} d_{KL}(\mu_t|\lambda_t)\,dG(t)<\infty,
	\]
where $\mu_t$ denotes the ``correct'' forecasts. If at least one agent uses an asymptotically accurate strategy, then prices $S_t$ are asymptotically accurate forecasts:
	\[
	\int_{[0,\infty)} d_{KL}(\mu_t|S_t)\,dG(t)<\infty,
	\]
and this holds at every point in time, not only at the beginning of a period. Compared with \cite{Zhitlukhin2026}, the new contributions are: 1) continuous time and 2) the necessity of the condition in Theorem~\ref{th1} (only sufficiency was proved in \cite{Zhitlukhin2026}).

The mathematical theory underlying the model and results of this paper originates in \cite{BlumeEasley1992}, which considered an evolutionary model of an investment market and investigated the survival of trading strategies. Other works extending the model of \cite{BlumeEasley1992} include \cite{EvstigneevHensSchenkHoppe2002,AmirEtAl2005} and \cite{AmirEtAl2013, EvstigneevTokaevaVanaeiZhitlukhin23}.
	
The paper is organized as follows. Section~\ref{sec:continuous} describes the continuous-time prediction market model. Section~\ref{sec:main} introduces the notion of a survival strategy and proves the main result, Theorem~\ref{th1}.
	
\section{A prediction market model with continuous-time forecasts}
	\label{sec:continuous}
	
Let $(\Omega,\mathcal F,P)$ be a probability space equipped with a filtration $\mathbb F=(\mathcal F_t)_{t\ge0}$ and let $(X_k)_{k=1,2,\ldots}$ be a sequence of random vectors $X_k=(X_k^1,\ldots,X_k^N)$ measurable with respect to $\mathcal F_k$, with nonnegative components $X_k^n\ge0$. We assume that the filtration $\mathbb F$ satisfies the usual conditions.
	
Let $[t]$ denote the integer part of $t$. The {\it forecast} of the vector $X_{[t]+1}$ at time $t\in[0,\infty)$ is defined as the conditional expectation $\E(X_{[t]+1}\mid\mathcal F_t)$. In practice, computing forecasts using probabilistic and statistical methods may be difficult due to the complexity of data collection and processing. The model proposed in \cite{Zhitlukhin2026} makes it possible to delegate the construction of forecasts to a set of agents. This section extends that model to continuous-time forecasts. The main difference in continuous time is that the forecast of $X_{[t]+1}$ is constructed at every time $t\in[0,\infty)$ and refined as time approaches $[t]+1$, whereas in the model of \cite{Zhitlukhin2026} it is constructed only at time $[t]$.
	
Consider a market with $M$ agents. At any time, $N$ types of contracts are traded. For each contract of type $n$, the market organizer makes a payment $X_t^n$ at integer times $t\ge1$. The organizer's objective is to elicit the information held by the agents. The sigma-algebra $\mathcal F_t$ represents the information available to agents by time $t$, so the fact of $\mathcal F_k$-measurability of $X_k$ means that the payoff becomes known to the agents at time $k$.
We assume that, for every integer $t\ge1$, the vectors $X_t$ satisfy the following condition:
	\begin{equation}
		\label{unit}
		X_t^n\ge 0, \qquad X_t^1+\ldots+X_t^N = 1.
	\end{equation}
Problems of estimating various probabilistic characteristics (conditional probabilities, expectations, moments, etc.) can be reduced to this setting by normalizing them, if necessary. For example, to obtain conditional probabilities $\P(A_{t+1}^n\mid\F_t)$ of certain random events, we may set $X_t^n=N^{-1}\I(A_t^n)$ and $X_t^{N+1}=1-\sum_{n=1}^N X_t^n$.
	
Contracts are created as follows.
The market organizer can issue and repurchase complete sets of contracts consisting of $x$ contracts of each type in unlimited quantities at price $x$.
By condition \eqref{unit}, the total payoff of such a set is equal to $x$.
Thus, the organizer's transactions are balanced, and the funds received from issuing contracts are fully allocated to their payoffs at the next time point. This is consistent with the fact that the market organizer is interested not in making a profit, but in eliciting the information held by the agents.
	
Agents may trade contracts both with the market organizer (in complete sets of contracts) and with one another (in arbitrary sets).
Trading between agents takes place at prices $S_t^n$, which are determined so as to satisfy the conditions of self-financing and absence of arbitrage (see \eqref{prices} for the formal definition); short selling is prohibited. The trading procedure is as follows:
at each integer time $t$, the payoffs $X_t^n$ on contracts from the previous period are made, after which the entire capital $W_t^m$ of each agent consists of cash; during the period $[t,t+1)$, contracts with payoffs $X_{t+1}$ are traded, and these payoffs become known at time $t+1$, while agents gradually spend their cash on these contracts.
	
We assume that time is divided into \emph{trading periods} of the form $[0,1),[1,2), \ldots$ At the beginning of each trading period, agents choose the fractions of their capital that they will use for trading during that period. The trading strategies of the agents are pairs $\sigma^m=(\nu^m,\lambda^m)$, where $\nu^m=(\nu_t^m)_{t\ge0}$ and $\lambda^m=(\lambda_t^m)_{t\ge0}$ are stochastic processes. The processes $\nu^m$ are scalar-valued and constant within each trading period, take values in $[0,1]$ and represent the fraction of capital that an agent spends on purchasing contracts (the remaining fraction $1-\nu_t^m$ is held as cash). The processes $\lambda_t^m=(\lambda_t^{m1},\ldots,\lambda_t^{mN})$ take values in the simplex $\Delta^N:=\{x\in\R_+^N:x^1+\cdots+x^N=1\}$ and specify the allocation of invested funds among contract types during the trading period. We assume that agents' strategies depend on the outcome $\omega\in\Omega$ in a progressively measurable way: $\nu_t^m=\nu_{[t]}^m$, where $\nu_k^m$ is an $\mathcal F_k$-measurable random variable (the fraction is chosen at the beginning of the trading period using the information available at that time), and $\lambda^m$ is a progressively measurable process. This is the case of ``simple'' strategies considered in \cite{Zhitlukhin2026}.

Fix a deterministic, nondecreasing, right-continuous function $G:\mathbb R_+\to\mathbb R_+$ with left limits, such that $G(0-)=0$ and $G(t+1-)-G(t-)=1$ for every integer $t\ge0$. The function specifies the fraction of invested funds that agents can allocate at time $t$. Here, the difference $G(\tau)-G(t-)$ represents the fraction of the funds reserved by agents for the period $[t,t+1)$ that has been spent by time $\tau\in[t,t+1)$. The condition $G(t+1-)-G(t-)=1$ means that the entire reserved amount must be spent by the end of the trading period, and that the measure $dG$ is a probability measure on each period $[t,t+1)$. The function $G$ is chosen by the market organizer and is known to all agents. 
	
For example, if $G(t)=([tk]+1)/k$, where $k\in\mathbb N$, then within each trading period discrete-time betting happens: agents allocate a fraction $1/k$ of their invested funds at $k$ time points $t,t+1/k,\ldots,t+(k-1)/k$ . For $k=1$, we recover the model of \cite{Zhitlukhin2026}. Another example is the function $G(t)=t$. In this case, agents allocate their funds continuously and uniformly (continuous-time betting).
	
We now explain how trading takes place within a period $[t,t+1)$, $t=0,1,\ldots$ At time $t$, agent $m$ reserves the amount $\nu_t^mW_t^m$ for purchasing contracts, while keeping the remainder $(1-\nu_t^m)W_t^m$ as cash until the end of the period. The reserved amount is spent gradually: by time $\tau\in[t,t+1)$, the fraction $G(\tau)-G(t-)$ has been spent, and ``at time~$\tau$'' the amount $\nu_t^mW_t^m\,dG(\tau)$ is allocated among the contracts in the proportions~$\lambda_\tau^m$. Thus, at current prices, this amount purchases $\lambda_\tau^{mn}\nu_t^mW_t^m\,dG(\tau)/S_\tau^n$ contracts of type $n$. Hence, the agent chooses what fraction of capital to invest during the period and how to allocate bets among contracts at each point in time, while the rate at which reserved funds are spent is the same for all agents and is determined by the organizer. At time $t+1$, each contract of type $n$ pays $X_{t+1}^n$, and the agent's capital at the beginning of the next period consists of these payoffs and the cash that was retained.
	
Let $W_t^m$ denote the cash held by agent $m$ at integer time $t$, after receiving the organizer's payments. We assume that each agent's initial capital is positive and deterministic.
	
Let $\pi_t^m=(g_t^m,h_t^{m1},\ldots,h_t^{mN})\in\R_+^{N+1}$ be the portfolio of agent $m$ at time $t$, where $h_t^{mn}$ is the number of contracts of type $n$ in the portfolio and $g_t^m$ is the amount of cash. The portfolio is given by the equalities:
	\[
	g_t^{m} = (1-\nu_{[t]}^m)W_{[t]}^m + \nu_{[t]}^mW_{[t]}^m\,(1-G(t)+G([t]-)), \qquad h_t^{mn}=\int_{[[t],\,t]}\frac{\lambda_{\tau}^{mn}\nu_{[t]}^m W_{[t]}^m}{S_\tau^n}dG(\tau).
	\]
Here, the term $\nu_{[t]}^mW_{[t]}^m(1-G(t)+G([t]-))$ accounts for the part of the agent's reserved cash that has not yet been spent by time $t$. Positivity of $S_\tau^n$ in the denominator is ensured by Proposition~\ref{prop-sum_capital}.
	
\emph{The self-financing condition} requires that, for all $t=0,1,\ldots$,
	\[
	W_{t+1}^m = g_t^m + \sum_{n=1}^N X_{t+1}^n h_{(t+1)-}^{mn},
	\]
where we denote
	$$
	h_{(t+1)-}^{mn}=\int_{[t,t+1)}\lambda_\tau^{mn}\nu_t^mW_t^m\,dG(\tau)/S_\tau^n.
	$$
that is, the payoffs received and the cash retained at the beginning of the trading day constitute the agent's capital at the beginning of the next period (we assume that the interest rate on the cash account is zero).
	
\emph{The no-arbitrage condition} for trading with the market organizer requires that, for all $t\ge0$,
	\[
	\sum_{n=1}^N S_t^n = 1,
	\]
otherwise, an immediate profit could be made by purchasing a complete set of contracts from other agents and selling it to the market organizer, or vice versa, by purchasing it from the organizer and selling it to other agents. Since the organizer is ready to sell and repurchase sets at any time, this would have created the arbitrage opportunity.
	
We show how the self-financing and no-arbitrage conditions determine contract prices. Since the organizer issues equal quantities of all types of contracts and short selling is prohibited, the number of units of each contract $V_t=h_t^{1n}+\cdots+h_t^{Mn}$ must be independent of $n$. Observe that
	$$
	V_t = \sum_{m=1}^Mh_t^{mn} = \sum_{m=1}^M\int_{[[t],\,t]}\frac{\lambda_{\tau}^{mn}\nu_{[t]}^m W_{[t]}^m}{S_\tau^n}dG(\tau).
	$$
Therefore, $\displaystyle{\sum_{m=1}^M\lambda_t^{mn}\nu_{[t]}^mW_{[t]}^m/S_t^n}$ is independent of $n$ for $dG$-almost every $t\ge0$. Here we use the fact that if the integrals of functions $f_n(\tau)$ over all intervals $[[t],\tau]$ coincide, then the measures $f_n\,dG$ coincide, and hence $f_n=f_k$ $dG$-almost everywhere. We define the price of contract $n$ for all $t\ge0$ by
	\begin{equation}
		\label{prices}
		S_t^n=
		\frac{\sum_{m=1}^M \lambda_t^{mn} \nu_{[t]}^m W_{[t]}^m} {\sum_{m=1}^M\nu_{[t]}^m W_{[t]}^m}.
	\end{equation}
With this definition, the preceding condition and the no-arbitrage condition are satisfied. Moreover, the self-financing condition yields
	\begin{equation}
		\label{capital}
		W_{t+1}^m = (1-\nu_t^m) W_t^m + \sum_{n=1}^N  X_{t+1}^n \int_{[t,t+1)}\frac{\lambda_{\tau}^{mn}\nu_{t}^m W_t^m}{S_\tau^n}dG(\tau), \quad t = 0,1,\ldots
	\end{equation}
The dynamics of $W_t$ are specified recursively and explicitly: given $W_t$, formula \eqref{prices} determines prices throughout the trading period $[t,t+1)$, after which equality \eqref{capital} determines~$W_{t+1}$. Thus, no implicit equations need to be solved. At times that carry no $dG$-mass, prices $S_t$ do not affect the dynamics of $W_t$.
	
Thus, for a given initial capital vector $W_0=(W_0^1,\ldots,W_0^M)$ and strategy profile $\Sigma=(\sigma^1,\ldots,\sigma^M)$, equations \eqref{prices}--\eqref{capital} fully describe the dynamics of contract prices and agents' capitals.
	
Note that equations \eqref{prices}--\eqref{capital} are meaningful only if their denominators are nonzero. The following proposition gives a sufficient condition for this.
	
	\begin{proposition}
		\label{prop-sum_capital}
Suppose that agent $m$ uses a strategy such that $\nu_t^m>0$ for all $t\ge0$ and $\lambda_t^{mn}>0$ for $dG$-almost every $t\ge0$, $n=1,\ldots,N$.
Then $W_t^m>0$ and $S_t^n>0$ for all $t\ge0$, $n=1,\ldots,N$.
Moreover, the aggregate capital of the agents $\bar W_t:=\sum_{k=1}^M W_t^k$ remains constant over time.
	\end{proposition}
	
The proof follows directly from formulas \eqref{prices}--\eqref{capital}: summing \eqref{capital} over $m$ and substituting \eqref{prices}, we obtain
	$$
	\bW_{t+1}=\sum_{m=1}^N(1-\nu_t^m)W_t^m+\sum_{n=1}^N X_{t+1}^n\int_{[t,t+1)}\sum_{m=1}^M\nu_t^mW_t^m\,dG(\tau)=\bW_t,
	$$
where we used $\displaystyle{\sum_{n=1}^N X_{t+1}^n=1}$ and $\displaystyle{\int_{[t,t+1)}dG=1}$. The inequalities $S_t^n>0$ and $W_t^m>0$ follow by induction over trading periods. Henceforth, we assume that in every strategy profile under consideration, at least one agent uses a strategy satisfying the conditions of this proposition. Without loss of generality, we may then take aggregate capital $\bar W_t$ to be equal to one.

\section{Survival strategies and convergence of forecasts}
	\label{sec:main}
	
In this section, we introduce the notion of a survival strategy and state the main result. Informally, a strategy is called survival if the capital of the agent using it does not tend to zero, regardless of the strategies used by the other agents. Theorem~\ref{th1} shows that precisely those agents whose forecasts are asymptotically accurate survive. Therefore, the presence of at least one such agent in the market makes contract prices asymptotically accurate forecasts.

\begin{definition}	
We say that a strategy $\sigma=(\nu,\lambda)$ is \textbf{survival} in the prediction market introduced above if, in every strategy profile satisfying the condition of Proposition~\ref{prop-sum_capital} in which agent $m$ uses this strategy, the following inequality holds:
		$$
		\liminf_{t \rightarrow \infty} W_t^m > 0.
		$$
\end{definition}
\noindent\
This notion is borrowed from evolutionary financial mathematics (see, e.g., \cite{BlumeEasley1992,AmirEtAl2013}).
	
We use the notation $d_{KL}(x|y)$ for the Kullback--Leibler divergence between elements $x,y\in\Delta^N$, regarded as probability distributions on a set of $N$ elements, i.e.,
	\[
	d_{KL} (x|y) = \sum_{n=1}^N x^n \ln\frac{x^n}{y^n}.
	\]
If $\xi,\eta$ are random vectors with values in $\Delta^N$, then $d_{KL}(\xi|\eta)=d_{KL}(\xi(\omega)|\eta(\omega))$ is the corresponding random Kullback--Leibler divergence. We adopt the conventions $0\ln0=0$ and $d_{KL}(x|y)=+\infty$ if $y^n=0<x^n$ for some $n$. The Gibbs inequality $d_{KL}(x|y)\ge0$ and the Pinsker inequality $2d_{KL}(x|y)\ge|x-y|^2$ hold, where $|\cdot|$ denotes the $\ell^1$-norm.
	
Let $\mu_t=(\mu_t^1,\ldots,\mu_t^N)$, $t\ge0$, be the random vector with components
	\[
	\mu_t^n = \E(X_{[t]+1}^n\mid \F_t).
	\]
The vectors $\mu_t$ are the ``correct'' forecasts of $X_{[t]+1}$. On each period $[k,k+1)$, the process $(\mu_t)$ is a martingale; hence, under the stated assumptions on the filtration, it has a càdlàg version, which we fix. We henceforth assume that $\mu_t^n>0$ almost surely. In this case, the strategy profile with $\nu_t>0$ and $\lambda_t=\mu_t$ for all $t\ge0$ is admissible by Proposition~\ref{prop-sum_capital}.

The following theorem provides a criterion for the survival of a strategy in the prediction market introduced above and establishes the convergence of the price vector to the correct forecasts.
	
	\begin{theorem}
		\label{th1}
Suppose that the strategy $\sigma=(\nu,\lambda)$ is such that there exists $\epsilon>0$ for which $\nu_t\ge\epsilon$ and $\lambda_t^n\ge\epsilon$ for all $t\ge0$ and $n=1,\ldots,N$. Then
		
{\rm (i)} the strategy $\sigma$ is survival if and only if
		\begin{equation}
			\label{correct-forecast}
			\int_{[0,\infty)} d_{KL}({\mu_t}|{\lambda_t})dG(t) < \infty\ \as
		\end{equation}
		
{\rm (ii)} if the strategy $\sigma$ is survival, then in any strategy profile containing $\sigma$ we have
		\begin{equation}
			\label{price-convergence}
			\int_{[0,\infty)} d_{KL}({\mu_t}|{S_t})dG(t) < \infty\ \as
		\end{equation}
In particular,
		$
		\displaystyle{\int_{[0,\infty)} |\mu_t - S_t|^2dG(t) < \infty\ \as}
		$
The integrals are understood with respect to the Lebesgue--Stieltjes measure $dG$ on $[0,\infty)$, including a possible atom at zero; \\
$|\cdot|$ denotes an arbitrary fixed norm on $\mathbb{R}^N$, and the inequalities involving integrals hold almost surely, i.e., for almost every $\omega$ the corresponding numerical integral is finite.
	\end{theorem}
	
	\begin{remark}
		{\rm
(i) In the proof of the sufficiency part of Theorem~\ref{th1}, the assumption $\nu_t\ge\epsilon$ is not used (only $\lambda_t^n\ge\epsilon$ is needed). Moreover, the proof establishes the existence of the limit $\lim_{t\to\infty}W_t^m>0$, not merely $\liminf_{t\to\infty}W_t^m>0$.
			
(ii) If $G(t)=([tk]+1)/k$, then $|S_{j/k}-\mu_{j/k}|\to0$ as $j\to\infty$. For $k=1$ (one bet at the beginning of each day), the sufficiency of condition (\ref{correct-forecast}) for survival and the convergence of prices were also established in \cite[Theorem 1]{Zhitlukhin2026}; the necessity of these conditions is new even for $k=1$.
			
(iii) If we set $G(t)=t$, statement (ii) of Theorem~\ref{th1} gives $$\int_{[0,\infty)}|S_t-\mu_t|^2\,dt<\infty,$$
which corresponds to continuous updating of the vector of ``correct'' forecasts $\mu_t$.
			
(iv) Theorem~\ref{th1} implies that, in order to obtain an asymptotically accurate forecast, the organizer only needs to observe prices $S_t$, without knowing which agents make correct forecasts.
		}
	\end{remark}
	
To prove Theorem~\ref{th1}, we need the following lemma.
	
	\begin{lemma}
		\label{lem:conv}
Let $Z=(Z_t)_{t=0,1, \ldots}$ be a generalized submartingale, i.e., an adapted sequence with $\E|Z_0|<\infty$, $\E(Z_{t+1}^+\mid\F_t)<\infty$, and $\E(Z_{t+1}\mid\F_t)\ge Z_t$ for all $t\ge0$ (see, for example, \cite[Chapter~VII, \S\,1, Definition~2]{Shiryaev04}). Let $U=(U_t)_{t\ge0}$ be a predictable sequence (that is, $U_{t+1}$ is $\F_t$-measurable) such that $Z_t\le U_t$ for all $t\ge0$. Let us denote value $A_t=\sum_{s=0}^{t-1}\E(Z_{s+1}-Z_s\mid\F_s)$. Then the finite limits $\lim_{t\to\infty}Z_t$ and $\lim_{t\to\infty}A_t$ exist almost surely on the set $\{\sup_t U_t<\infty\}$.
	\end{lemma}
\begin{proof}[Proof of Lemma \ref{lem:conv}]
For $a>0$, let $\tau_a=\inf\{t\ge0:U_{t+1}\ge a\}$ ($\inf\varnothing=\infty$); this is a stopping time since $U_{t+1}$ is $\F_t$-measurable. The stopped sequence $Z_t^a=Z_{t\wedge\tau_a}$ satisfies $Z_t^a\le\max(a,Z_0)$ and is a generalized submartingale, since $$\E(Z_{t+1}^a-Z_t^a\mid\F_t)=\I(\tau_a>t)\E(Z_{t+1}-Z_t\mid\F_t)\ge0.$$
By induction, the upper bound implies $\E|Z_t^a|<\infty$, so $Z^a$ is a submartingale with $\sup_t\E(Z_t^a)^+<\infty$. Hence, by Doob's convergence theorem (\cite[Chapter~VII, \S\,4, Theorem~1]{Shiryaev04}), it converges almost surely to a finite limit. Its compensator is $A_{t\wedge\tau_a}$, and the martingale $M_t^a=Z_t^a-A_{t\wedge\tau_a}$ in the Doob decomposition is bounded above by $\max(a,Z_0)$ and therefore also converges almost surely. Consequently, $A_{t\wedge\tau_a}$ converges as well. Finally, note that $\{\sup_t U_t<\infty\}=\bigcup_{a>0}\{\tau_a=\infty\}$.
	\end{proof}
	
\begin{proof}[Proof of Theorem \ref{th1}]
Firstly, we prove part {\rm (i)}. Suppose that condition (\ref{correct-forecast}) holds. Consider an arbitrary strategy profile in which agent~1 uses strategy $\sigma$; by assumption, $\lambda_t^n\ge\epsilon$ and $\nu_t\ge\epsilon$.
Define the sequences $U=(U_t)_{t\ge0}$ and $Z=(Z_t)_{t\ge0}$ as follows:
		\[
		U_0 = 0,\qquad
		U_{t+1} = U_t + \nu_t \E\left(\int_{[t,t+1)}d_{KL}({\mu_\tau}|{\lambda_\tau})dG(\tau)\,\Big|\,\mathcal F_t\right), \qquad
		Z_t = \ln W_t^1 + U_t.
		\]
The sequence $U$ is predictable and nondecreasing by the Gibbs inequality, and $$U_{t+1}-U_t\le-\ln\epsilon,$$
since $\displaystyle{d_{KL}(\mu|\lambda)\le\max_n\ln(1/\lambda^n)\le-\ln\epsilon}$.
		
We show that condition (\ref{correct-forecast}) implies convergence of the sequence
		$$
		L_t = \sum_{s = 0}^{t-1} \E\left(\int_{[s,s+1)}d_{KL}({\mu_\tau}|{\lambda_\tau})dG(\tau)\,\Big|\, \F_s\right).
		$$
Set
		$$
		\xi_s=\int_{[s-1,s)}d_{KL}(\mu_\tau|\lambda_\tau)\,dG(\tau),\quad s = 1,2,\ldots
		$$
These are $\F_s$-measurable random variables, and $0\le\xi_s\le-\ln\epsilon$. Note that the events $\{\sum_s\xi_s<\infty\}$ and $\{\sum_s\E(\xi_s\mid\F_{s-1})<\infty\}$ coincide almost surely by \cite[Chapter~VII, \S\,5, Corollary~1 to Theorem~2, formula (10)]{Shiryaev04}. Condition \eqref{correct-forecast} is equivalent to $\sum_s\xi_s<\infty$, and hence $L_\infty<\infty$. Since
		$$U_{t+1}-U_t=\nu_t(L_{t+1}-L_t)\le L_{t+1}-L_t,$$ 
the sequence $U$ converges to a finite limit.
		
We show that $Z$ is a local submartingale. More precisely, we show that $Z$ is a generalized submartingale, i.e., $\E(Z_{t+1}^+\mid\F_t)<\infty$ and $\E(Z_{t+1}\mid\F_t)\ge Z_t$. By Proposition~\ref{prop-sum_capital}, we have $W_t^1\le\bar W_t=1$, so $\ln W_t^1\le0$ and $Z_t\le U_t$. It follows that
		$
		\E (Z_t^+ \mid \mathcal F_{t-1})\le U_t < \infty.
		$
Furthermore, formula \eqref{capital} gives
		\begin{multline*}
			\ln W_{t+1}^1 - \ln W_t^1
			= \ln\left(\nu_t \sum_{n=1}^N X_{t+1}^n\int_{[t,t+1)}\frac{\lambda_\tau^n}{S_\tau^n}dG(\tau) + 1-\nu_t \right)
			\ge\\
			\nu_t\ln\left(\sum_{n=1}^N X_{t+1}^n\int_{[t,t+1)}\frac{\lambda_\tau^n}{S_\tau^n}dG(\tau)\right) \ge \nu_t \sum_{n=1}^N X_{t+1}^n\int_{[t,t+1)}\ln \frac{\lambda_\tau^n}{S_\tau^n}dG(\tau),
		\end{multline*}
where we used the concavity of the logarithm three times: for the convex combination with weights $\nu_t$ and $1-\nu_t$, for the combination with weights $X_{t+1}^n$, and when applying Jensen's inequality to the integral with respect to the measure $dG$ on $[t,t+1)$. Thus,
		\begin{multline}
			\label{ineq}
			\E (\ln W_{t+1}^1 - \ln W_t^1 \mid \F_t) \ge \nu_t \sum_{n=1}^N\E\left(X_{t+1}^n\int_{[t,t+1)}\ln \frac{\lambda_\tau^n}{S_\tau^n}dG(\tau)\,\Big|\, \F_t\right) =\\
			\nu_t \sum_{n=1}^N\int_{[t,t+1)}\E\left(\E\left(X_{t+1}^n\,\Big|\, \F_\tau\right)\ln \frac{\lambda_\tau^n}{S_\tau^n}\,\Big|\, \F_t\right)dG(\tau) =\\ 
			\nu_t \sum_{n=1}^N\E\left(\int_{[t,t+1)}\mu_\tau^n\ln \frac{\lambda_\tau^n}{S_\tau^n}dG(\tau)\,\Big|\, \F_t\right).
		\end{multline}
In the first equality, we applied Fubini's theorem for conditional expectations, which is applicable because the integrand is bounded: by \eqref{prices}, $S_\tau^n\ge\lambda_\tau^{1n}\nu_t^1W_t^1\ge\epsilon^2W_t^1$, and by \eqref{capital}, $W_{t+1}^1\ge\epsilon W_t^1$ (since $S_\tau^n\le1$ and $\lambda_\tau^n\ge\epsilon$). Consequently, $-\ln\epsilon\le\ln(\lambda_\tau^n/S_\tau^n)\le-\ln(\epsilon^{t+2}W_0^1)$. In the first equality, we also used the tower property of conditional expectation, since $\lambda_\tau$ and $S_\tau$ are $\F_\tau$-measurable for $dG$-almost every $\tau$. In the second equality we again used Fubini's theorem and the fact that $\E(X_{t+1}^n\mid\F_\tau)=\mu_\tau^n$ holds for $dG$-almost every $\tau$.
		
Adding $U_{t+1}-U_t$ to both sides of inequality (\ref{ineq}), we obtain
		$$\E(Z_{t+1} - Z_t \mid \F_t)  \ge \nu_t \E\left(\int_{[t,t+1)}d_{KL}(\mu_\tau|S_\tau)dG(\tau)\,\Big|\, \F_t\right) \ge 0,$$
where the right-hand side is nonnegative by the Gibbs inequality. Thus, $Z$ is a generalized submartingale and $Z_t\le U_t$, where $U$ is predictable and $\sup_tU_t<\infty$ almost surely (since $U$ converges). Therefore, by Lemma~\ref{lem:conv}, the finite limits $\lim_{t\to\infty}Z_t$ and $\lim_{t\to\infty}A_t$ exist, where $A$ is the compensator of $Z$. Since $U$ converges, the finite limit $\lim_{t\to\infty}\ln W_t^1$ also exists. It follows that $\lim_{t\to\infty}W_t^1>0$, and hence strategy $\sigma$ is survival.
		
Now suppose that $\sigma$ is a survival strategy, and consider the profile $\Sigma=(\hat\sigma,\sigma)$, where $\hat\sigma=(\hat\nu,\hat\lambda)$, $\hat\nu_t\equiv1$, and $\hat\lambda_t=\mu_t$. This profile is admissible since agent~1 (using strategy $\hat\sigma$) satisfies the condition of Proposition~\ref{prop-sum_capital}, since $\mu_t^n>0$. By the definition of a survival strategy, $\sigma$ must also survive in this profile; that is, $\liminf_{t\to\infty}W_t^2>0$. Note that strategy $\sigma$ is now used by agent~2, whereas in the sufficiency part of the proof it was used by agent~1.
		
Define the sequence $Y_t:=\ln W_t^1$. By Proposition~\ref{prop-sum_capital}, we have $Y_t^+=0$. We obtain
		\begin{multline*}
			\E (Y_{t+1} - Y_t \mid \F_t) \ge \nu_t \sum_{n=1}^N\E\left(X_{t+1}^n\int_{[t,t+1)}\ln \frac{\mu_\tau^n}{S_\tau^n}dG(\tau)\,\Big|\, \F_t\right) =\\
			\nu_t \sum_{n=1}^N\int_{[t,t+1)}\E\left(\E\left(X_{t+1}^n\,\Big|\, \F_\tau\right)\ln \frac{\mu_\tau^n}{S_\tau^n}\,\Big|\, \F_t\right)dG(\tau) =
			\nu_t \sum_{n=1}^N\E\left(\int_{[t,t+1)}\mu_\tau^n\ln \frac{\mu_\tau^n}{S_\tau^n}dG(\tau)\,\Big|\, \F_t\right).
		\end{multline*}
Here conditional expectations are understood in the generalized sense. Fubini's theorem is applicable since $X_{t+1}^n\ln(\mu_\tau^n/S_\tau^n)$ is bounded above by the $\F_t$-measurable quantity $-\ln W_t^1$ (because $S_\tau^n\ge\mu_\tau^nW_t^1$) and the inequalities hold: 
\[
\E(\mu_\tau^n\ln(\mu_\tau^n/S_\tau^n)\mid\mathcal F_\tau)\ge\mu_\tau^n\ln\mu_\tau^n\ge-1/e.
\] 
		
Thus, $Y$ is a generalized submartingale bounded above by zero. By Lemma~\ref{lem:conv} (with $U\equiv0$), both $Y$ and its compensator $A$ converge almost surely. Note that in the profile $(\hat\sigma,\sigma)$, formula \eqref{prices} gives $S_\tau=\dfrac{W_t^1\mu_\tau+\nu_tW_t^2\lambda_\tau}{W_t^1+\nu_tW_t^2}$ for $\tau\in[t,t+1)$, and hence,
applying the Pinsker inequality with the $\ell^1$-norm, we obtain the following lower bound for $A$:
		\begin{multline*}
			A_{t+1} - A_t \ge \sum_{n=1}^N\E\left(\int_{[t,t+1)}\mu_\tau^n\ln \frac{\mu_\tau^n}{S_\tau^n}dG(\tau)\,\Big|\, \F_t\right) \ge
			\E\left(\int_{[t,t+1)}\frac{|\mu_\tau - S_\tau|^2}{2}dG(\tau)\,\Big|\, \F_t\right) =\\
			\left(\frac{\nu_t W_t^2}{W_t^1 + \nu_t W_t^2}\right)^2 \E\left(\int_{[t,t+1)}\frac{|\mu_\tau - \lambda_\tau|^2}{2}dG(\tau)\,\Big|\, \F_t\right).
		\end{multline*}
		
Since $\liminf_{t\to\infty}W_t^2>0$ and $\nu_t\ge\epsilon$, we have almost surely
		$$
		\liminf_{t\rightarrow \infty}\left(\frac{\nu_tW_t^2}{W_t^1+\nu_tW_t^2}\right)^2\ge\liminf_{t\rightarrow \infty}(\epsilon W_t^2)^2>0,$$ 
and $A_\infty<\infty$ implies $C_\infty<\infty$, where we set
		$$
		C_t = \sum_{s = 0}^{t-1} \E\left(\int_{[s,s+1)}\frac{|\mu_\tau - \lambda_\tau|^2}{2}dG(\tau)\,\Big|\, \F_s\right).
		$$
Note that $C_t$ is the compensator of the nonnegative submartingale
		$$B_t = \int_{[0,t)}|\mu_\tau - \lambda_\tau|^2 dG(\tau),\quad t = 0,1,\ldots$$
Therefore, by \cite[Chapter~VII, \S\,5, Theorem~2(a) or Corollary~1, formula (10)]{Shiryaev04}, the submartingale $B$ converges ($B_t$ is integrable since $|\mu-\lambda|^2\le4$). Using the inequality $\ln x\le x-1$, we obtain
		$$
		d_{KL}(\mu_t|\lambda_t) \le \frac{|\mu_t - \lambda_t|^2}{\varepsilon},
		$$
		$$
		\sum_{n=1}^N\mu^n\ln\frac{\mu^n}{\lambda^n}\le\sum_{n=1}^N\mu^n\left(\frac{\mu^n}{\lambda^n}-1\right)=\sum_{n=1}^N\frac{(\mu^n-\lambda^n)^2}{\lambda^n}\le\frac1\epsilon\sum_n(\mu^n-\lambda^n)^2\le\frac1\epsilon|\mu-\lambda|^2,
		$$
where in the equality we used the fact that $\sum_{n=1}^N(\mu^n-\lambda^n)=0$.
Consequently,
		$$
		\int_{0}^\infty d_{KL}({\mu_t}|{\lambda_t})dG(t) \le \frac{1}{\varepsilon}\int_0^\infty|\mu_t - \lambda_t|^2dG(t),
		$$
and thus condition (\ref{correct-forecast}) is proved.
		
We now prove part {\rm (ii)}. Consider an arbitrary profile in which agent~1 uses strategy~$\sigma$. Let $Z$ be the same sequence as in the proof of part {\rm (i)}. Since $\sigma$ is survival, condition \eqref{correct-forecast} holds by part~(i), and, as shown in the proof of (i), $U$ converges and $Z$ is a generalized submartingale satisfying $Z_t\le U_t$. Denote by $L$ the compensator of the submartingale~$Z$, that is,
		\[
		L_0 = 0,\quad L_t = \sum_{s=0}^{t-1} \E(Z_{s+1} - Z_s \mid \F_s).
		\]
It follows from Lemma~\ref{lem:conv} that on the set $\{\sup_tU_t<\infty\}$, which has probability one, the finite limit $L_\infty$ exists; here $U$ is the same sequence as in part (i). Since $U$ converges to a finite limit, $A_\infty$ also exists and is finite almost surely. By the inequality established in part (i), we have
		$$
		L_{t+1}-L_t=\E(Z_{t+1}-Z_t\mid\F_t)\ge\nu_t \E\left(\int_{[t,t+1)}d_{KL}(\mu_\tau|S_\tau)dG(\tau)\,\Big|\, \F_t\right).
		$$
It follows that
		$$
		\frac{1}{\varepsilon}\left(A_{t+1} - A_t\right) \ge \E\left(\int_{[t,t+1)}d_{KL}(\mu_\tau|S_\tau)dG(\tau)\,\Big|\, \F_t\right).
		$$
The right-hand side is the increment of the compensator of the nonnegative submartingale
		$$
		B_t = \int_{[0,t)} d_{KL}(\mu_\tau|S_\tau)dG(\tau), \quad t = 0,1,\ldots
		$$
Therefore, by \cite[Chapter~VII, \S\,5, Corollary~1]{Shiryaev04}, this submartingale also converges, which proves (\ref{price-convergence}). The integrability of $B_t$ follows from the estimates
		$$
		d_{KL}(\mu_\tau|S_\tau)\le\max_n\ln(1/S_\tau^n)\le-\ln(\epsilon^2W_t^1)\le-\ln(\epsilon^{t+2}W_0^1).
		$$
Applying Pinsker's inequality, we obtain
		$$
		\int_{[0,\infty)} |S_t - \mu_t|^2dG(t) < \infty\ \as
		$$
\end{proof}
	
The authors are deeply grateful to M.V. Zhitlukhin for fruitful discussions and helpful comments.
	
	\phantomsection
\addcontentsline{toc}{section}{References}
	\printbibliography
	
\end{document}